\documentclass[%
aip,
rsi,
amsmath,amssymb,
reprint,
]{revtex4-1}

\usepackage{graphicx}
\usepackage{dcolumn}
\usepackage{bm}
\usepackage[utf8]{inputenc}
\usepackage[T1]{fontenc}
\usepackage{mathptmx}
\usepackage{etoolbox}
\usepackage{gensymb}
\usepackage{hyperref}
\usepackage{siunitx}
\usepackage{xcolor}
\DeclareSIUnit\gauss{G}
\usepackage{caption}
\usepackage{subcaption}
\usepackage{adjustbox}
\ExplSyntaxOn
\seq_new:N \l__strike_seq
\box_new:N \l__strike_box
\dim_new:N \l__strike_dim

\cs_new_protected:Npn \__strike_word:n #1
  {
    \hbox_set:Nn \l__strike_box {#1}
    \dim_set:Nn \l__strike_dim { \box_wd:N \l__strike_box }
    \hbox_overlap_right:n
      { \tex_vrule:D width \l__strike_dim ~ height 0.6ex depth -0.5ex \scan_stop: }
    \box_use:N \l__strike_box
  }

\cs_new_protected:Npn \__strike_space:
  {
    \tex_leaders:D \tex_hrule:D height 0.6ex depth -0.5ex
    \tex_hskip:D \tex_fontdimen:D 2 \tex_font:D
      ~ plus \tex_fontdimen:D 3 \tex_font:D
      ~ minus \tex_fontdimen:D 4 \tex_font:D \scan_stop:
  }

\NewDocumentCommand \strike { m }
  {
    \leavevmode
    \seq_set_split:Nnn \l__strike_seq { ~ } {#1}
    \seq_remove_all:Nn \l__strike_seq { }
    \seq_map_indexed_inline:Nn \l__strike_seq
      {
        \int_compare:nNnF {##1} = { 1 } { \__strike_space: }
        \__strike_word:n {##2}
      }
  }
\ExplSyntaxOff

\makeatletter
\def\@email#1#2{%
 \endgroup
 \patchcmd{\titleblock@produce}
  {\frontmatter@RRAPformat}
  {\frontmatter@RRAPformat{\produce@RRAP{*#1\href{mailto:#2}{#2}}}\frontmatter@RRAPformat}
  {}{}
}%
\def\active@comma{,}%
\makeatother

\begin{document}

\title{A Next-Generation Bitter-Type Electromagnet for Cold Atom Experiments} 

\author{Henry Ando}
\author{Leon Gold}
\author{Geyue Cai}
\affiliation{The James Franck Institute and Department of Physics, The University of Chicago, Chicago, Illinois 60637, USA}
\affiliation{The Enrico Fermi Institute, The University of Chicago, Chicago, Illinois 60637, USA}
\author{Shaozhen Yang}
\author{Mohit Verma}
\author{David DeMille}
\affiliation{The James Franck Institute and Department of Physics, The University of Chicago, Chicago, Illinois 60637, USA}
\affiliation{William H. Miller III Department of Physics and Astronomy, Johns Hopkins University, Baltimore, Maryland 21218, USA}
\author{Cheng Chin$^*$}
\email[]{cchin@uchicago.edu}
\affiliation{The James Franck Institute and Department of Physics, The University of Chicago, Chicago, Illinois 60637, USA}
\affiliation{The Enrico Fermi Institute, The University of Chicago, Chicago, Illinois 60637, USA}

\date{\today}

\begin{abstract}
We present the design, construction, and characterization of an upgraded Bitter-type electromagnet optimized for generating large, continuous-duty magnetic fields in cold atom experiments. Building upon the design reported in Sabulsky \textit{et al.}~\cite{Sabulsky2013} and our experience over the past decade, this iteration (1) improves water distribution to the coil, minimizing possible leaks, (2) reduces heating caused by rising electrical contact resistance, and (3) standardizes and simplifies components for 3D printing, laser cutting, and waterjet cutting. 
The new coil has a low electrical resistance of \SI{7.3(2)}{\milli\ohm} and thermal resistance of \SI{6.7}{\celsius\per\kilo\watt}. Overall, the design modifications presented here eliminate the bus-bar hot spot of the previous design and reduce operational risks, providing an easily maintainable magnetic field source for demanding ultracold atom experiments.
\end{abstract}


\maketitle 

\begin{figure}[t]
    \centering
    \includegraphics[width=0.44\textwidth]{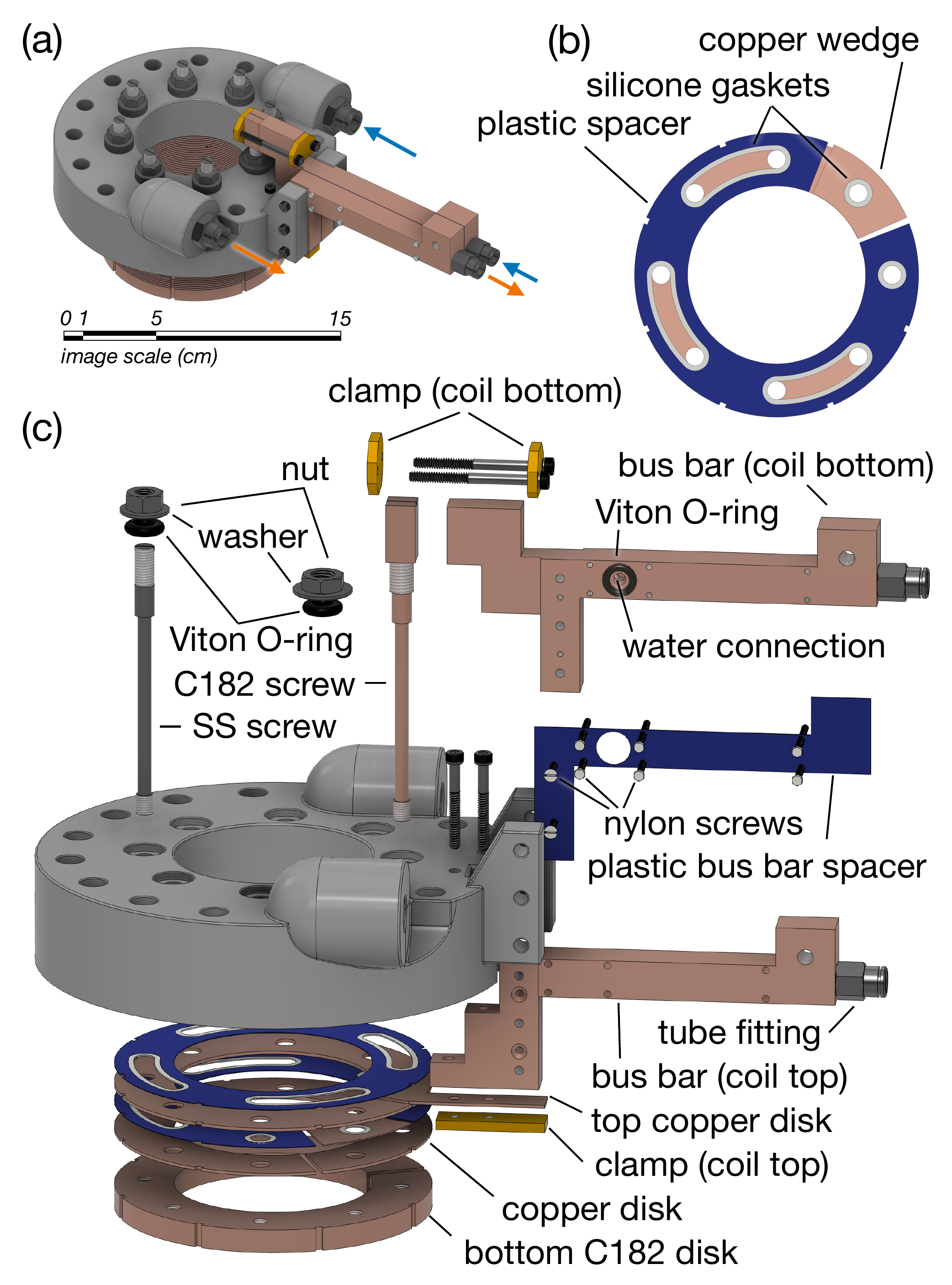}
     \caption{Bitter coil design and components. (a) An assembled improved Bitter coil with water-cooled bus bars. Water inlets (outlets) are labeled with blue (orange) arrows. (b) A single copper disk is covered with a plastic insulating spacer to prevent it from shorting to the next layer, silicone gaskets to seal the water into well-defined cooling channels (see Fig.~\ref{fig:water}(c)), and a thinner copper wedge that fills the gap in the spacer and connects adjacent disks to form the helical current path. (c) The key parts of the new Bitter coil design are shown in an expanded view. The bus bars are labeled (coil bottom) and (coil top), referring to whether they connect to the bottom or top of the coil stack.}\label{fig:parts}
\end{figure}

\section{Introduction}\label{introduction}

Modern cold atom experiments require the generation of large and highly stable magnetic fields, rapid field control, and exceptional thermal stability. Using Feshbach resonances to tune atomic interactions or produce molecules can require magnetic fields up to \SI{1000}{\gauss} and precision down to the mG level\cite{Chin2010}. In this context, a key technical challenge is engineering magnetic field sources that can handle high power dissipation without introducing thermal drifts or structural risks to the surrounding vacuum apparatus, all within a small footprint to preserve optical access to the experiment. 

The most common approach to generate magnetic fields for cold atom experiments uses wound, hollow-core copper wire coils. Bitter coils\cite{Bitter1936} are a popular alternative  \cite{Sabulsky2013,Luan2014,Hataway2026,Koirala2026}, and other novel designs have been explored as well\cite{Long2018,Roux2019,Parry2014}. Bitter coils offer key advantages over wound hollow-core wire coils: (1) Parallel cooling. The water cooling channels run in parallel rather than in series with the electrical current, resulting in a more uniform temperature distribution across the coil body. (2) Low hydrodynamic resistance. The wider, shorter internal fluid paths offer significantly less resistance to water flow, reducing the required pumping pressure and thus the flow-induced vibration associated with high-velocity turbulent flow. (3) Higher magnetic field at lower inductance. Bitter coils are made by connecting copper disks, which compared to hollow-core wire coils offers a higher copper packing ratio, a radial current distribution that favors magnetic field generation, and a lower electrical inductance. (4) Standard manufacturing processes. A Bitter coil can be made using 3D printing, laser and waterjet cutting, and standard machining processes, all of which feature high precision and repeatability. (5) Lastly, Bitter coils do not require epoxy and can be easily disassembled and reassembled.

After over a decade of continuous operational use on our cesium-lithium quantum mixture experiment\cite{Tung2013,Johansen2017,Cai2026}, we have identified two primary long-term vulnerabilities in our original architecture\cite{Sabulsky2013}. First, the electrical contact resistance of the bolts that carry current into and out of the primary coil stack tends to increase over time due to thermal cycling and surface oxidation. This causes runaway localized heating that is difficult to service due to physical access limitations. Second, the traditionally machined plastic water-distribution manifold was prone to cracking and leaking over a long lifetime of thousands of thermal cycles.

In this work, we present a comprehensive redesign that resolves these vulnerabilities and improves overall performance. The basic coil stack geometry (31 turns of 1-mm-thick copper disks with 31.75 mm inner and 50.80 mm outer radii) is the same as in the previous version\cite{Sabulsky2013}; our design modifications focus instead on the current delivery and water distribution systems, drawing inspiration from recent developments in complex Bitter geometries\cite{Siegel2021}. Our updated current delivery system decouples mechanical clamping forces from the electrical pathways, replacing failure-prone internal threaded contacts with flat, easily accessible, and water-cooled terminal surfaces. Additionally, our new monolithic 3D printed water manifold reduces the number of external water connections to the coil body from eight down to two and completely avoids failure-prone metal-plastic pipe thread connections. With these structural improvements, the bus bars, which previously ran more than \SI{40}{\celsius} above the supply water, now warm by less than \SI{1}{\celsius}, and the hottest point on the coil rises by less than \SI{6}{\celsius} when producing a \SI{1000}{\gauss} field with a \SI{315}{\ampere} continuous current in a coil pair. We believe the design will be substantially more robust and maintainable than its predecessor.

\section{Current delivery system}\label{currentdeliverysystem}
\begin{figure}[t]
    \centering
    \includegraphics[width=0.45\textwidth]{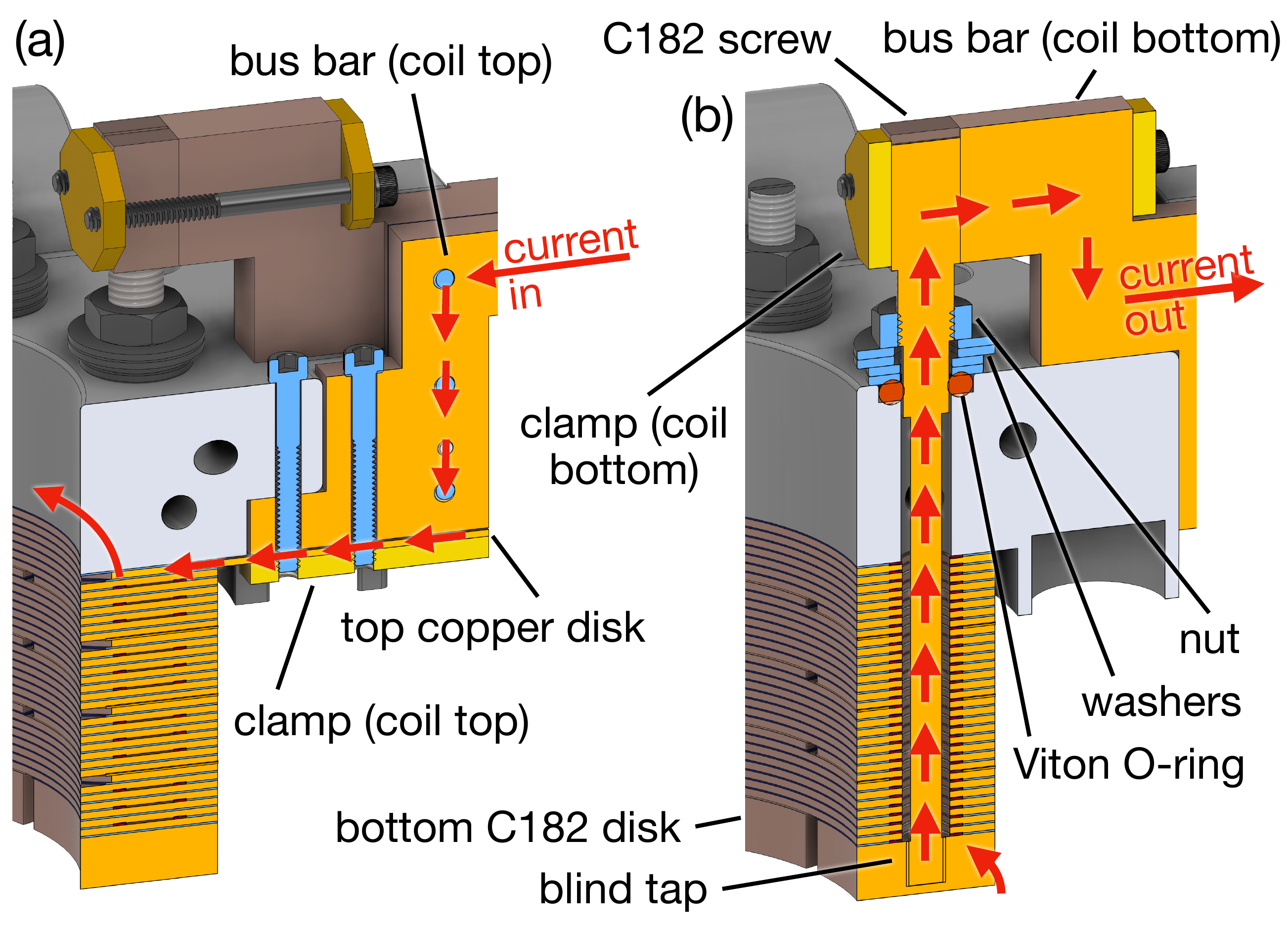}
     \caption{Cross-section view of the electric current path into and out of the coil through the bus bars. (a) A tongue of copper extends out from the top copper disk of the coil and is clamped securely to the bus bar by a small clamping block from below. (b) The bottom C182 disk is electrically and mechanically connected to a C182 clamping screw through a blind tap. The C182 screw is electrically connected to the bus bar through a large flat surface that is securely clamped, and a separate nut with a Viton O-ring allows independent sealing and compression of coil stack. In the cross-section views, white sections indicate plastic, blue sections indicate steel, orange sections indicate copper, and yellow sections (clamps) indicate brass. }\label{fig:current}
\end{figure}

There are two main electrical issues in the original design arising from the connections between the bus bars and the coil stack. First, the current-carrying connections lacked sufficient surface area, flatness, and compression to conduct efficiently. Second, these connections would oxidize over time, resulting in increased contact resistance, which was difficult to resolve because the connection points were inaccessible. In the new design, we seek to address these issues with a number of innovations. 

In the updated design, the direction of the compression screws is reversed relative to the previous design\cite{Sabulsky2013}. They are installed now from the water distribution manifold downward into blind-tapped holes in the bottom C182 disk (Figs.~\ref{fig:parts}(c) and \ref{fig:current}(b), see the stainless steel (SS) and C182 screws). This enables us to largely separate the mechanical and electrical roles of the C182 screw that carries current from the bottom of the coil to the bus bar. Now, a nut provides mechanical compression on the coil while the electrical connection is made by a flat surface pressed securely onto the bus bar by the clamp (coil bottom), see Figs.~\ref{fig:parts}(c) and \ref{fig:current}(b). Thus, the bus bar can be removed and the connection cleaned, without breaking the water seal. Should the threaded connection between the current-carrying screw and the bottom plate need to be serviced, the blind taps allow the current-carrying screw to be removed through the top of the water distribution manifold without creating a leak at the bottom of the coil.

Meanwhile, the connection between the incoming bus bar and the top copper disk of the coil is now made directly, by adding a tongue of metal to the top layer, which is clamped to the bottom of the incoming bus bar, see Figs.~\ref{fig:parts}(c) and \ref{fig:current}(a). The contact area here is larger and flatter than the previous design\cite{Sabulsky2013}, and the bus bar can be removed and all relevant surfaces cleaned/deoxidized if need be, without creating any leaks. 

Another general improvement is that all components serving both electrical and mechanical purposes are now made of the chromium-copper alloy C182 instead of brass, inspired by Siegel \textit{et al.}\cite{Siegel2021}. C182 has roughly three times the electrical conductivity of the C360 brass used in the previous design and a substantially higher yield strength, which matters because this current-carrying screw also carries the axial preload compressing the coil stack. Containing no zinc, it is also not susceptible to dezincification in contact with the cooling water. Because the clamping blocks carry negligible current, material selection is less critical, and brass remains suitable.

In the previous design\cite{Sabulsky2013}, the bus bars also generated substantial heat, frequently reaching temperatures more than \SI{40}{\celsius} hotter than the supply water temperature during normal operation. The updated design eliminates this problem by water-cooling the bus bars. The bus bars are now cooled via internal machined water channels, and water is circulated from one bus bar to the other via a pass-through sealed by a Viton O-ring (Fig.~\ref{fig:parts}(c)). The two bus bars are  held together via nylon screws and separated by a thin plastic bus bar spacer to prevent shorting. This configuration allows both bus bars to be cooled with a single supply/return water line pair, which is convenient but not necessary; it is also possible to cool each bus bar separately. The bus bars pictured here are also longer than generally needed due to space constraints of our specific system.

\section{Water distribution system}
\begin{figure}[tpb]
    \centering  
    \includegraphics[trim={0cm 0cm 0cm 0cm}, clip, width=0.45\textwidth]{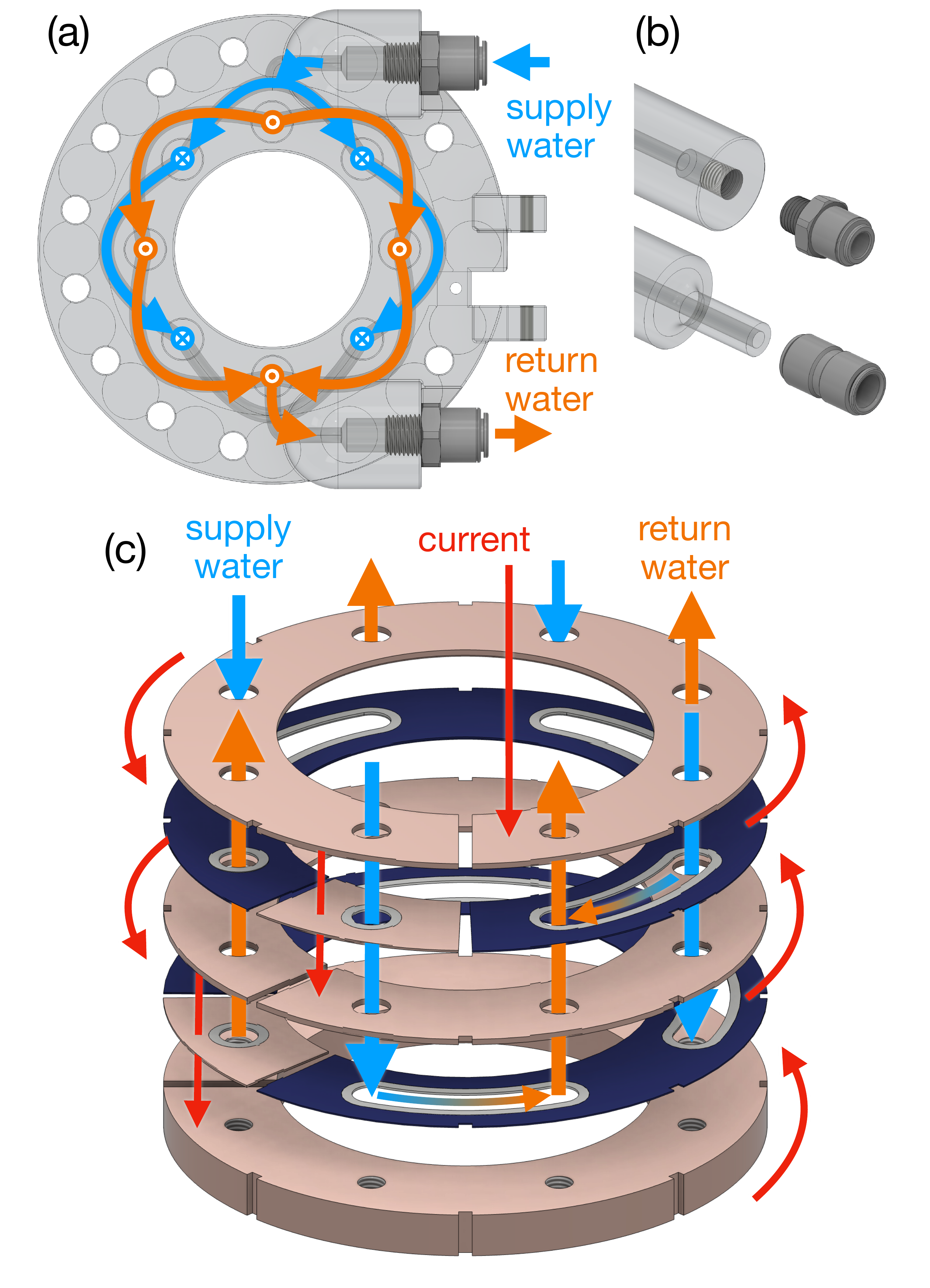}
     \caption{Cooling water distribution. (a) Water flow in the internal channels of the 3D printed water distribution manifold.
     (b) Two ways to connect external water tubes to 3D printed water distribution manifolds: NPT threads with plastic male NPT fittings and plastic pipe thread sealant, or 3D printing external tube geometry for use with push-to-connect fittings.
     (c) Water and current flow within the body of the Bitter coil. Supply water is indicated by blue arrows, return water by orange arrows, and electric current flow by red arrows.}
     \label{fig:water}
\end{figure}

\begin{figure}[tpb]
    \centering
    \includegraphics[width=0.48\textwidth]{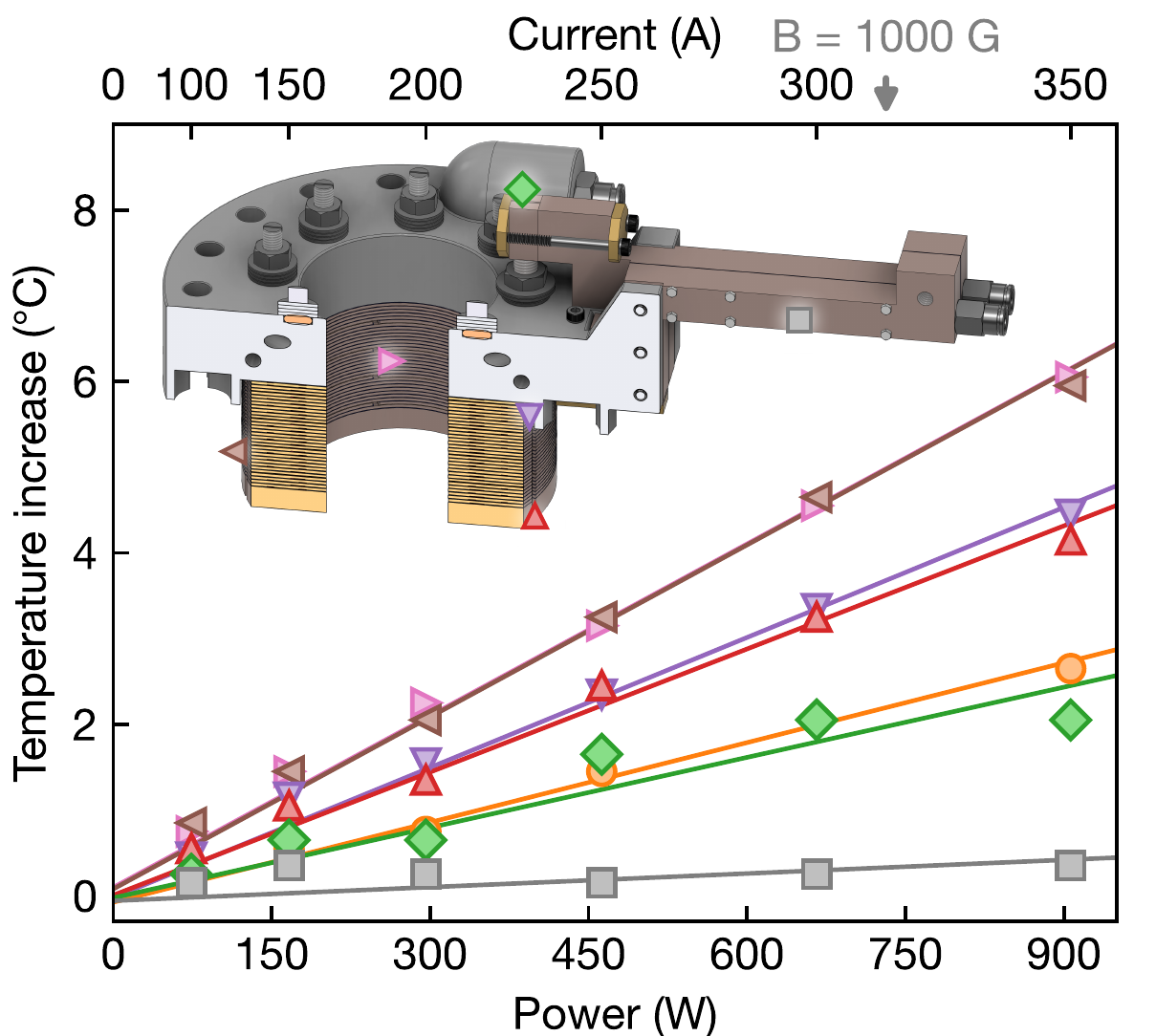}
     \caption{Heating relative to water supply in various parts of the coil as a function of dissipated power. The return water temperature is indicated by orange circles, the bus bar temperature by grey squares, the C182 screw temperature by green diamonds, the C182 disk temperature by red triangles, and the temperature at other points on the coil by triangles in other colors. The measurement locations are shown on the coil diagram in the top left. The measurements were made with thermocouples. All measurements are taken with \SI{3.8}{\liter\per\minute} of water flowing through the coil, at a pressure drop of \SI{40}{\kilo\pascal}. The supply water temperature is approximately \SI{21}{\celsius}. Applied current is plotted on the top $x$-axis for ease of comparison; the power is obtained from the coil resistance and applied current. The current at which the magnetic field $B$ of a coil pair reaches \SI{1000}{\gauss} is labeled in grey on the upper axis. Solid lines are linear fits to the data. The steepest fitted slope (brown data, outside of coil near the bottom) is \SI{6.7}{\celsius\per\kilo\watt}. The bus bars (grey squares) are cooled with a separate water inlet-outlet pair with a flow rate of \SI{1}{\liter\per\minute}, and show almost no appreciable temperature increase. }
     \label{fig:temp}
\end{figure}

The primary issue encountered with the water distribution system in the past was leaks when the plastic around a female-tapped National Pipe Thread Taper (NPT) fitting cracks. Once a crack forms, little can be done to remedy the problem in the long term. Metal male NPT fittings threaded into plastic female NPT threads are generally discouraged because plastic is much weaker than metal, especially under tension. Moreover, plastic and metal have different coefficients of thermal expansion, so with thermal cycling, the metal fittings expand and contract relative to their plastic sockets, gradually stressing the material until it eventually cracks.

The prior design was additionally prone to leaks due to its four water inlets and four outlets. These eight water connections were necessary due to the geometry limitations of traditional machining, and all eight featured metal NPT fittings screwed into plastic female threads.  

In the new design, we leverage the capabilities of 3D printing to address both of the above issues. 3D printing the water distribution manifold allows us to reduce the number of water inlets and outlets from four each to one each, by routing the water between the vertical channels through internal 3D printed water channels, see Fig.~\ref{fig:water}. This technique was also used by Siegel \textit{et al}.\cite{Siegel2021}. We find that stereolithography (SLA) printing is well-suited for creating accurate and watertight parts, and in this work we use the clear Surgical Guide Resin from Formlabs with a relatively high heat-deflection temperature of \SI{70}{\celsius}.

We also report on two ways to avoid screwing metal male NPT fittings into female plastic threads, see Fig.~\ref{fig:water}(b). One is simply switching from metal to plastic male NPT threads and using plastic pipe thread sealant paste. The other is by 3D printing an external \SI{12.7}{\mm} (0.5\,in.) diameter tube, onto which a normal push-to-connect tube fitting can be installed without modification. This eliminates any tensile strain on the plastic piece. We have achieved secure, leak-free connections with both techniques.

\section{Results}\label{results}

Electrically, the resistance is measured with the four-point method of Sabulsky \textit{et al.} Fig.~3(b)\cite{Sabulsky2013} to be \SI{7.3(2)}{\milli\ohm}, \SI{1.4}{\milli\ohm} lower than the \SI{8.7(1)}{\milli\ohm} reported in the previous version\cite{Sabulsky2013}. Much of the resistance improvement comes from the redesigned bus bar contacts. The inductance of the new coil is measured with the method described in Sabulsky \textit{et al.}~\cite{Sabulsky2013} to be \SI{42.6(1)}{\micro\henry}, comparable to the \SI{47.4(1)}{\micro\henry} of the previous version\cite{Sabulsky2013} and to the theoretical prediction of \SI{45.8}{\micro\henry}\cite{Kratz2013,Sabulsky2013}. Magnetic field measurements with a fluxgate magnetometer show a per-coil magnetic field of \SI{1.59(3)}{\gauss\per\ampere} at a distance of \SI{17}{\mm} from the outer face of the bottom C182 disk (the coil face closest to the atoms), consistent with theoretical calculations which predict a value of \SI{1.56}{\gauss\per\ampere}\cite{Wang2013,Sabulsky2013}. This corresponds to a total field of \SI{3.18(6)}{\gauss\per\ampere} for a pair of coils with facing surfaces \SI{34}{\mm} apart and the field evaluated at the midpoint.

The temperature performance of the new coil is shown in Fig.~\ref{fig:temp}. At \SI{3.8}{\liter\per\minute} of flow, the temperature increase of the hottest measured point on the coil rises at about \SI{6.7}{\celsius\per\kilo\watt}, and the spread in temperatures across the coil body is less than \SI{3}{\celsius\per\kilo\watt}. The previous version reported \SI{4}{\celsius\per\kilo\watt} at a single point near the bottom of the coil at the same flow rate; the most comparable data in Fig.~\ref{fig:temp} are the red triangles, which have a slope of \SI{4.8}{\celsius\per\kilo\watt}. The multi-point temperature measurement performed in this work characterizes the spread in temperatures across the coil and demonstrates the lack of dangerous hot spots. There is no appreciable heating of the bus bars now, whereas the uncooled bus bars of the old coil would regularly exceed \SI{65}{\celsius} (more than \SI{40}{\celsius} above the supply water temperature) during normal operation at \SI{300}{\ampere}. This demonstrates the importance of water-cooling all the current-carrying elements of the coil. 

\section{Conclusion}\label{conclusion}

We have described a simple and scalable Bitter electromagnet for cold atom experiments alongside other potential uses in industry or quantum computing. During long-term, high-field operation the coil exhibits stable resistance, temperatures, and magnetic fields. The new coil features improved thermal and electrical performance compared to its predecessor, keeping temperature variations low even when generating large magnetic fields. The new water cooling system is simpler and more robust than its predecessor, eliminating the key failure modes of the previous generation. Overall, we believe that the new design will be better-performing, more reliable, and easier to produce at scale than its predecessor.

\begin{acknowledgments}
We thank K. Patel, M. McDonald, and J. Trisnadi for their valuable early advice on the design modifications. H. A. would like to acknowledge helpful discussions with D. Barker. We would like to acknowledge the UChicago MRSEC for use of its facilities. This work was supported by the National Science Foundation (NSF) under Grant Nos. PHY-2409612 and PHY-2208024, and by the Air Force Office of Scientific Research under Award No. FA9550-21-1-0447. H. A. acknowledges support by the NSF Graduate Research Fellowship under Grant No. DGE 1746045. M. V. acknowledges support from the Natural Sciences and Engineering Research Council of Canada (NSERC).\\
\end{acknowledgments}

\section*{Author declarations}

Aspects of this manuscript are the subject of a patent application filed by The University of Chicago with The USPTO.\\

\section*{Data/File Availability}

The design files and data for this work are publicly available at \texttt{\href{https://github.com/henryando/Bitter-Coil-Materials}{github.com/henryando/Bitter-Coil-Materials}}, along with a detailed assembly guide.\\

\section*{References}

%
%

%

\bibliography{bittercoilRSI}

@article{Bitter1936,
  title = {The {{Design}} of {{Powerful Electromagnets Part II}}. {{The Magnetizing Coil}}},
  author = {Bitter, F.},
  year = {1936},
  month = dec,
  journal = {Review of Scientific Instruments},
  volume = {7},
  number = {12},
  pages = {482--488},
  issn = {0034-6748},
  doi = {10.1063/1.1752068},
  urldate = {2024-06-20}
}

@article{Long2018,
  title = {All-Optical Production of \${\textasciicircum}\{6\}{\textbackslash}mathrm\{\vphantom\}{{Li}}\vphantom\{\}\$ Molecular {{Bose-Einstein}} Condensates in Excited Hyperfine Levels},
  author = {Long, Yun and Xiong, Feng and Gaire, Vinod and Caligan, Cameron and Parker, Colin V.},
  year = {2018},
  month = oct,
  journal = {Physical Review A},
  volume = {98},
  number = {4},
  pages = {043626},
  publisher = {American Physical Society},
  doi = {10.1103/PhysRevA.98.043626},
  urldate = {2024-06-20}
}

@article{Luan2014,
  title = {A Modified {{Bitter-type}} Electromagnet and Control System for Cold Atom Experiments},
  author = {Luan, Tian and Zhou, Tianwei and Chen, Xuzong and Ma, Zhaoyuan},
  year = {2014},
  month = feb,
  journal = {Review of Scientific Instruments},
  volume = {85},
  number = {2},
  pages = {024701},
  issn = {0034-6748},
  doi = {10.1063/1.4864051},
  urldate = {2024-06-20}
}

@article{Parry2014,
  title = {Note: {{High}} Turn Density Magnetic Coils with Improved Low Pressure Water Cooling for Use in Atom Optics},
  shorttitle = {Note},
  author = {McKay Parry, Nicholas and Baker, Mark and Neely, Tyler and Carey, Thomas and Bell, Thomas and {Rubinsztein-Dunlop}, Halina},
  year = {2014},
  month = aug,
  journal = {Review of Scientific Instruments},
  volume = {85},
  number = {8},
  pages = {086103},
  issn = {0034-6748},
  doi = {10.1063/1.4892375},
  urldate = {2024-06-20}
}

@article{Roux2019,
  title = {Compact Bulk-Machined Electromagnets for Quantum Gas Experiments},
  author = {Roux, Kevin and Cilenti, Barbara and Helson, Victor and Konishi, Hideki and Brantut, Jean-Philippe},
  year = {2019},
  month = apr,
  journal = {SciPost Physics},
  volume = {6},
  number = {4},
  pages = {048},
  issn = {2542-4653},
  doi = {10.21468/SciPostPhys.6.4.048},
  urldate = {2024-06-20},
  langid = {english}
}

@article{Sabulsky2013,
  title = {Efficient Continuous-Duty {{Bitter-type}} Electromagnets for Cold Atom Experiments},
  author = {Sabulsky, Dylan O. and Parker, Colin V. and Gemelke, Nathan D. and Chin, Cheng},
  year = {2013},
  month = oct,
  journal = {Review of Scientific Instruments},
  volume = {84},
  number = {10},
  pages = {104706},
  publisher = {American Institute of Physics},
  issn = {0034-6748},
  doi = {10.1063/1.4826498},
  urldate = {2022-02-28}
}

@article{Siegel2021,
  title = {A {{Bitter-type}} Electromagnet for Complex Atomic Trapping and Manipulation},
  author = {Siegel, J. L. and Barker, D. S. and Fedchak, J. A. and Scherschligt, J. and Eckel, S.},
  year = {2021},
  month = mar,
  journal = {Review of Scientific Instruments},
  volume = {92},
  number = {3},
  pages = {033201},
  issn = {0034-6748},
  doi = {10.1063/5.0026812},
  urldate = {2023-08-12}
}

@article{Hataway2026,
  title = {Reconfigurable {{Bitter}}-Type Electromagnet for {{Zeeman}} Slowing},
  author = {Hataway, Emma G. and Falk, Emma K. and O'Neill, Kaia E. and Berghof, Morgan P. and Olsen, Ben A.},
  year = 2026,
  month = oct,
  journal = {Review of Scientific Instruments},
  volume = {97},
  number = {10},
  pages = {103202},
  issn = {0034-6748},
  doi = {10.1063/5.0350903},
  urldate = {2026-10-29}
}

@article{Koirala2026,
  title = {Efficient Water-Cooled {{Bitter-type}} Electromagnet for {{Zeeman}} Slowing in Cold-Atom Experiments},
  author = {Koirala, Rishav and Olsen, Ben A.},
  date = {2026-03-27},
  year = {2026},
  journal = {Review of Scientific Instruments},
  shortjournal = {Rev. Sci. Instrum.},
  volume = {97},
  number = {3},
  pages = {033205},
  issn = {0034-6748},
  doi = {10.1063/5.0309624},
  url = {https://doi.org/10.1063/5.0309624},
  urldate = {2026-08-11},
}

@article{Chin2010,
  title = {Feshbach Resonances in Ultracold Gases},
  author = {Chin, Cheng and Grimm, Rudolf and Julienne, Paul and Tiesinga, Eite},
  year = 2010,
  month = apr,
  journal = {Reviews of Modern Physics},
  volume = {82},
  number = {2},
  pages = {1225--1286},
  publisher = {American Physical Society},
  doi = {10.1103/RevModPhys.82.1225},
  urldate = {2022-03-02},
}

@article{Tung2013,
  title = {Ultracold Mixtures of Atomic \$\textbraceleft\textbraceright\textasciicircum\textbraceleft 6\textbraceright\${{Li}} and \$\textbraceleft\textbraceright\textasciicircum\textbraceleft 133\textbraceright\${{Cs}} with Tunable Interactions},
  author = {Tung, Shih-Kuang and Parker, Colin and Johansen, Jacob and Chin, Cheng and Wang, Yujun and Julienne, Paul S.},
  year = 2013,
  month = jan,
  journal = {Physical Review A},
  volume = {87},
  number = {1},
  pages = {010702},
  publisher = {American Physical Society},
  doi = {10.1103/PhysRevA.87.010702},
  urldate = {2023-02-17},
  }

@article{Johansen2017,
  title = {Testing Universality of {{Efimov}} Physics across Broad and Narrow {{Feshbach}} Resonances},
  author = {Johansen, Jacob and DeSalvo, B. J. and Patel, Krutik and Chin, Cheng},
  year = 2017,
  month = aug,
  journal = {Nature Physics},
  volume = {13},
  number = {8},
  pages = {731--735},
  publisher = {Nature Publishing Group},
  issn = {1745-2481},
  doi = {10.1038/nphys4130},
  urldate = {2022-02-28},
  copyright = {2017 Nature Publishing Group},
  langid = {english}
}

@book{Wang2013,
  title={Practical design of magnetostatic structure using numerical simulation},
  author={Wang, Qiuliang},
  year={2013},
  publisher={John Wiley \& Sons}
}

@book{Kratz2013,
  title={Principles of pulsed magnet design},
  author={Kratz, Robert and Wyder, Peter},
  year={2013},
  publisher={Springer Science \& Business Media}
}

@article{Cai2026,
  title = {Fermion {{Mediated Pairing}} in the {{Ruderman-Kittel-Kasuya-Yosida}} to {{Efimov Transition Regime}}},
  author = {Cai, Geyue and Ando, Henry and McCusker, Sarah and Chin, Cheng},
  year = 2026,
  month = feb,
  journal = {Physical Review Letters},
  volume = {136},
  number = {8},
  pages = {083403},
  publisher = {American Physical Society},
  doi = {10.1103/w7rd-2qpv},
  urldate = {2026-02-26},
}

\end{document}